\documentclass[%
 reprint,
 amsmath,amssymb,
 aps,
]{revtex4-2}

\usepackage{graphicx}
\usepackage{dcolumn}
\usepackage{bm}
\usepackage[T1]{fontenc}
\usepackage{hyperref}
\usepackage[dvipsnames]{xcolor}
\begin{document}
\title{Phase-Resolved Electronic Structure of van der Waals ferromagnet Fe$_{5-x}$GeTe$_2$}

\author{Khadiza Ali$^{1,2,5}\dagger$}\thanks{These authors contributed equally to this work.}
\author{Craig Polley$^{2,6}\dagger$}
\author{Balasubramanian Thiagarajan$^{2}$}
\author{Gerardina Carbone$^{2}$}
\author{Tao Wang $^{3,4}$}
\author{Paula Angulo-Portugal $^{3}$}
\author{Frederik Schiller $^{3}$}
\author{Laura Fernández $^{3}$}
\author{Bing Zhao $^{1}$}
\author{Saroj P. Dash $^{1,7}$}

\affiliation{%
 $^1$Department of Microtechnology and Nanoscience, Chalmers University of Technology, SE-41296, Göteborg, Sweden 
}%

\affiliation{%
 $^2$MAX IV Laboratory, Lund University, Fotongatan 2, Lund 22484, Sweden
}%

 \affiliation{%
 $^3$ Centro de F\'{\i}sica de Materiales (CFM-MPC), Donostia San Sebasti\'an 20018, Spain
}%
\affiliation{%
$^4$Donostia International Physics Center, E-20018 Donostia-San Sebasti\'an, Spain
}%
\affiliation{%
$^5$Department of Physics, BITS Pilani, Hyderabad Campus, Hyderabad, 500078, Telangana, India
}%
\affiliation{%
 $^6$School of Physics, University of Melbourne, Melbourne, VIC 3010, Australia
}%

\affiliation{%
 $^7$Wallenberg Initiative Materials Science for Sustainability, Department of Microtechnology and Nanoscience, Chalmers University of Technology, SE-41296, Göteborg, Sweden
}%

\date{\today}

\begin{abstract}
Van der Waals magnets with broken inversion symmetry provide a route to generate self-spin–orbit torque and chiral magnetic interactions that can stabilize topological spin textures. The Fe-rich Fe$_N$GeTe$_2$ family (N=3,4,5) is particularly promising for such devices because it combines high-temperature ferromagnetism, strong spin–orbit coupling, and structurally tunable Fe sublattices, offering opportunities for new spintronic devices. However, realizing these functionalities in a reproducible manner requires microscopic control of Fe stoichiometry and vacancy ordering, which can modify crystal symmetry, magnetic interactions, and electronic states. Here, we combine atomic-resolution scanning tunnelling microscopy with spatially resolved core-level and angle-resolved photoemission spectroscopy to reveal the phase-resolved electronic structure of nominal Fe$_{5-x}$GeTe$_2$ for the first time. We show that Fe deficiency is accommodated through spatially segregated domains with distinct structural and electronic fingerprints. The Fe$_{5}$GeTe$_2$ phase exhibits a reconstruction of its electronic structure associated with Fe(1)-sublattice ordering, whereas Fe$_{4}$GeTe$_2$ is unchanged over the same temperature range. These findings identify local Fe stoichiometry and Fe-sublattice organization as key microscopic parameters governing the electronic states from which spin–orbit torques and chiral magnetic interactions can emerge. Spatial control of these phases therefore provides a materials-design pathway toward reproducible spintronic devices with room-temperature van der Waals magnets.
\end{abstract}
\maketitle
Magnetic van der Waals materials provide a new platform for integrating tunable magnetism, strong spin–orbit coupling, and electrical control within atomically thin structures \cite{Zhao2026b}. Beyond their reduced dimensionality, these materials offer extensive opportunities to manipulate crystal symmetry through layer number, stacking, interfaces, atomic substitution, and vacancy ordering \cite{Zhang2026,Chen2022,Ngaloy2024} . In particular, breaking inversion symmetry can generate momentum-dependent spin textures and current-induced nonequilibrium spin polarization, enabling spin–orbit torques without requiring a separate heavy-metal spin-source layer\cite{Zhang2024,Pandey2025,Zhao2026a,Zhao2025}. The same symmetry breaking can permit antisymmetric Dzyaloshinskii–Moriya interactions, thereby favouring chiral domain walls and topological spin textures such as skyrmions and merons \cite{Powalla2023,Zhang2022,Schmitt2022,Chakraborty2022,Yang2020} . Therefore, a detailed understanding of the structural and electronic behavior of these magnetic van der Waals materials is important for realizing a platform in which spin generation, magnetic order, and electrical manipulation coexist within a single layer. 

In this context, the Fe$_N$GeTe$_2$ family ($N$=3,4,5) has attracted considerable attention for applications in spintronic devices, owing in large part to their very high Curie temperatures, itinerant magnetism, and tunable magnetic anisotropy. They have enabled demonstration of proof of concept devices such as tunnel magnetoresistance, spin-valves, skyrmions and spin–orbit-torque-driven magnetization control   \cite{Zhao2023b,Wang2018,Alghamdi2019,Lin2020,Wang2019, Albarakati2019,Zhao2023a,Xiao2026,Pal2026,Gao2026}. Increasing the Fe content generally enhances the magnetic ordering temperature, with Fe$_{5}$GeTe$_2$ exhibiting ferromagnetism up to 300 K  \cite{May2019b, Zhao2023b}. An additional opportunity arises from the structural complexity of the Fe-rich members of this family. When inversion symmetry is broken by Fe-site ordering, chemical substitution, asymmetric stacking, or interfaces, the resulting low-symmetry electronic structure can support unconventional canted magnetism and efficient spin–orbit torques \cite{Zhao2023b,Zhao2023a}. Broken inversion symmetry can also enable Dzyaloshinskii–Moriya interactions, providing a microscopic route toward chiral magnetic structures \cite{Schmitt2022,Casas2023,Birch2024}. However, reproducibly harnessing these phenomena requires precise knowledge of the atomic structure and electronic states from which they originate as they all are sensitive to crystal symmetry, band filling, and the local chemical environment. 

\begin{figure*}
    \centering
	\includegraphics{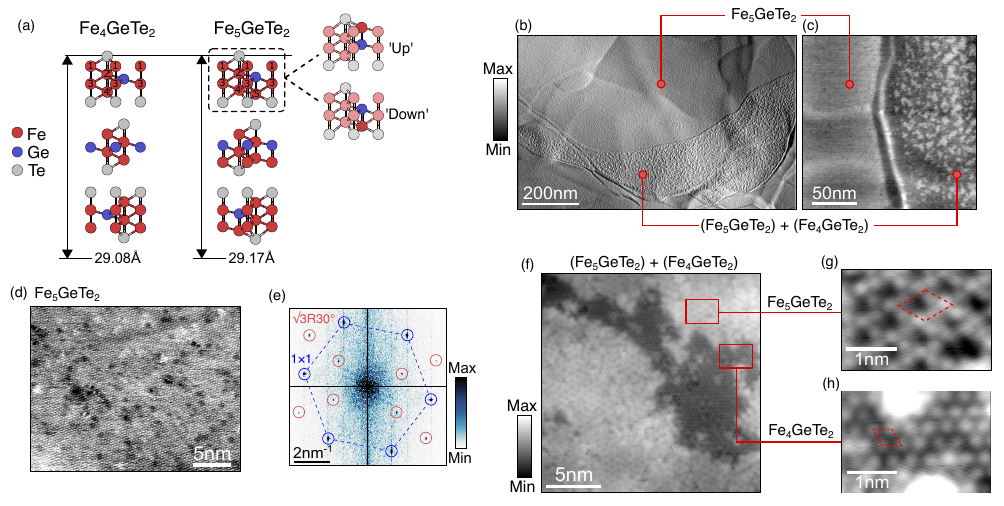}
	\caption{
		\footnotesize{Crystal structure and topography of Fe$_{5-x}$GeTe$_2$. (a) Schematic depiction of the crystal structure of Fe$_4$GeTe$_2$ and Fe$_5$GeTe$_2$. Both systems consist of three ABC stacked monolayers. The fifth Fe atom in Fe$_5$GeTe$_2$ can occupy either an \lq{}up\rq{} or \lq{}down\rq{} configuration, and tends to do so in a $(\sqrt{3}\times\sqrt{3})$R30\textdegree{} in-plane ordered fashion.  (b,c) Representative large-area room-temperature STM topography images clearly showing two qualitatively different domains (V$_\textrm{bias}$ = 600~mV,  {I} = 6~nA (b), V$_\textrm{bias}$ = 1~V,  {I} = 3~nA (c)). (d,e) Atomic resolution room-temperature STM topography and Fourier transform of an Fe$_5$GeTe$_2$ region, clearly showing the characteristic $(\sqrt{3}\times\sqrt{3})$R30\textdegree{} superstructure in the Fourier components (V$_\textrm{bias}$ = 600~mV,  {I} = 1~nA). (f) Atomic resolution STM topography image at T=4~K of a mottled region. Magnified insets (g,h) show by red overlay the unit cells. The lighter regions conform to the $(\sqrt{3}\times\sqrt{3})$R30\textdegree{} superstructure expected of Fe$_5$GeTe$_2$, while the darker regions have a pure $(1 \times 1)$ ordering consistent with Fe$_4$GeTe$_2$ (V$_\textrm{bias}$ = -40~mV,  {I} = 0.8~nA.}
	}
\label{fig:STM}
\end{figure*}

While reports of successful Fe$_3$GeTe$_2$ synthesis are already 20 years old\cite{Deiseroth2006}, studies of Fe$_5$GeTe$_2$ are more recent \cite{Stahl2018,May2019b} and many basic aspects of its physical properties still await clarification. One of the factors behind this is the tendency for grown crystals to be off-stoichiometric through iron deficiency, i.e. Fe$_{5-x}$GeTe$_2$ \cite{Ni2026,Schmitt2022,Saini2026}. Whether this implies a uniform distribution of iron vacancies or iron-rich and iron-poor domains has been unclear. As the properties of different phases nontrivially differ, considerable confusion will arise if, in a given study, the measurement is not dominated by a domain with a single, known iron content. A second source of complexity concerns the split-site nature of the fifth layer iron atoms, such that either \lq{}up\rq{} or \lq{}down\rq{} configurations can occur within any given monolayer, as depicted in Figure \ref{fig:STM}a. The consequences of long-range ordering of these split sites into an \lq{}up-down-up\rq{} or \lq{}down-up-down\rq{} $(\sqrt{3}\times\sqrt{3})$R30\textdegree{} superstructure have been observed\cite{Ly2021,Ershadrad2022,Ghosh2023,Walve2024}. However, disentangling the effects of split-site ordering from those of iron-deficiency-driven phase segregation remains an open challenge, requiring spatially resolved structural and spectroscopic measurements capable of identifying and characterizing domains with well-defined stoichiometry. 

Here, we combine atomic-resolution scanning tunneling microscopy, spatially resolved core-level photoemission, and micro-angle-resolved photoemission spectroscopy to reveal for the the first time how Fe deficiency is accommodated in Fe$_{5-x}$GeTe$_2$. We identify spatially segregated Fe$_5$GeTe$_2$ and Fe$_4$GeTe$_2$ domains with distinct atomic structures, Fermi surfaces, and temperature-dependent electronic structure. These results show that Fe deficiency generates electronically distinct phases rather than homogeneous point disorder, establishing local stoichiometry and Fe-sublattice organization as key control parameters for the symmetry and magnetic interactions of Fe$_{5-x}$GeTe$_2$. Besides highlighting this fact as a potential cause for confusion in the existing literature, our phase-resolved electronic structure provides for the first time clear and unambiguous views of the electronic structure in each domain, which can be useful for understanding and engineering symmetry-enabled phenomena, including spin–orbit torques and chiral spin textures, in van der Waals magnets.


We investigated a bulk crystal of nominal composition Fe$_5$GeTe$_2$, and focus on the existence and distribution of iron deficient domains. For all presented microscopy and spectroscopy measurements the same crystal was used (from HQ Graphene). Before each measurement it was freshly exfoliated in ultra-high vacuum (UHV). This provides a consistent set of measurements, that are not influenced by oxidation or contamination. We show that stoichiometrically pure regions of Fe$_5$GeTe$_2$ and Fe$_4$GeTe$_2$ coexist, and while the distribution and size of the domains can be expected to vary greatly between different growth batches, probes with sufficiently high spatial resolution can locate and study relatively pure domains of each.

To determine whether Fe deficiency in Fe$_{5-x}$GeTe$_2$ is accommodated as homogeneous vacancy disorder or through spatial segregation into distinct phases, we first examine its structural organization across multiple length scales. Establishing this structural landscape is essential for interpreting the spatially resolved electronic structure and for distinguishing the effects of local stoichiometry from those of Fe(1) split-site ordering. In Figure \ref{fig:STM}a we show the unit cells of bulk Fe$_4$GeTe$_2$ and Fe$_5$GeTe$_2$. While Fe$_3$GeTe$_2$ consists of two AB stacked monolayers, Fe$_4$GeTe$_2$ and Fe$_5$GeTe$_2$ consist of three ABC stacked monolayers. Compounds with x\textgreater5 have not been synthesized, and are predicted to be thermodynamically unstable\cite{Seo2020}. Experimentally determined c-axis lattice parameters are indicated for each system \cite{Deiseroth2006,Seo2020,May2019a}.

In Figure \ref{fig:STM}b-d we show topographic scanning tunneling microscope (STM) measurements, acquired from different exfoliations of the same bulk Fe$_5$GeTe$_2$ crystal. The large-area scan frames in Fig. \ref{fig:STM}b,c clearly show two distinct domains, one uniform in appearance and the other mottled. As we will show in subsequent discussion, the smooth region corresponds to stoichiometric Fe$_5$GeTe$_2$ while the mottled regions consist of a random mixture of Fe$_5$GeTe$_2$ (light) and Fe$_4$GeTe$_2$ (dark). The size and distribution of the smooth and mottled domains varies considerably throughout the crystal and between cleaves, and the same is true of the light and dark regions within the mottled domains.

While atomic resolution measurements of the Fe$_5$GeTe$_2$ regions at room temperature (Fig. \ref{fig:STM}d) do not exhibit an obvious superstructure, their Fourier transforms (Fig. \ref{fig:STM}e) nonetheless reveal the $(\sqrt{3}\times\sqrt{3})$R30\textdegree{} ordering that is characteristic of Fe$_5$GeTe$_2$. This modulation derives from long-range ordering of the fifth Fe atom into \lq{}up\rq{} and \lq{}down\rq{} split-site configurations\cite{Ly2021}. Higher resolution images at $T$=4~K inside a mottled region of the surface (Fig. \ref{fig:STM}f-h) directly resolve the $(\sqrt{3}\times\sqrt{3})$R30\textdegree{} ordering of the lighter regions and the pure $1\times1$ ordering of the darker region. A histogram analysis of Fig. \ref{fig:STM}f shows that the darker regions are on average lower by $\approx$0.5\AA. These observations are consistent with the darker phase being Fe$_4$GeTe$_2$, which does not possess the split-site of Fe$_5$GeTe$_2$ and hence does not exhibit $(\sqrt{3}\times\sqrt{3})$R30\textdegree{} ordering at any temperature. Note that we would not necessarily expect the height difference observed by STM to simply be the difference in c-axis lattice parameters ($\Delta$c = 0.1\AA), as if there are multiple layers of Fe$_4$GeTe$_2$ the c-axis difference will accumulate. A similar observation was made by Ly regarding the existence of two phases on the Fe$_5$GeTe$_2$ surface, only one of which shows $(\sqrt{3}\times\sqrt{3})$R30\textdegree{} ordering\cite{Ly2021}. They also attributed the second region to local vacancies of the fifth Fe atom, i.e. regions of Fe$_4$GeTe$_2$. A recent STM study by Luo also observed the same mixture of \lq{}clean\rq{} and \lq{}mottled\rq{} phases\cite{Luo2025}, and drew similar conclusions about the nature of each phase based on the presence or absence of superstructure ordering. In that work the \lq{}clean\rq{} Fe$_5$GeTe$_2$ region showed much weaker $(\sqrt{3}\times\sqrt{3})$R30\textdegree{} Fourier components, which the authors attributed to a predominant, vacancy-stabilized \lq{}all-up\rq{} configuration of the fifth Fe atom. In what follows, we will for the first time pair structural STM observations with spectroscopic photoemission measurements, lending strong support to our assignment of the different phases present. 

\begin{figure*}
    \centering
	\includegraphics{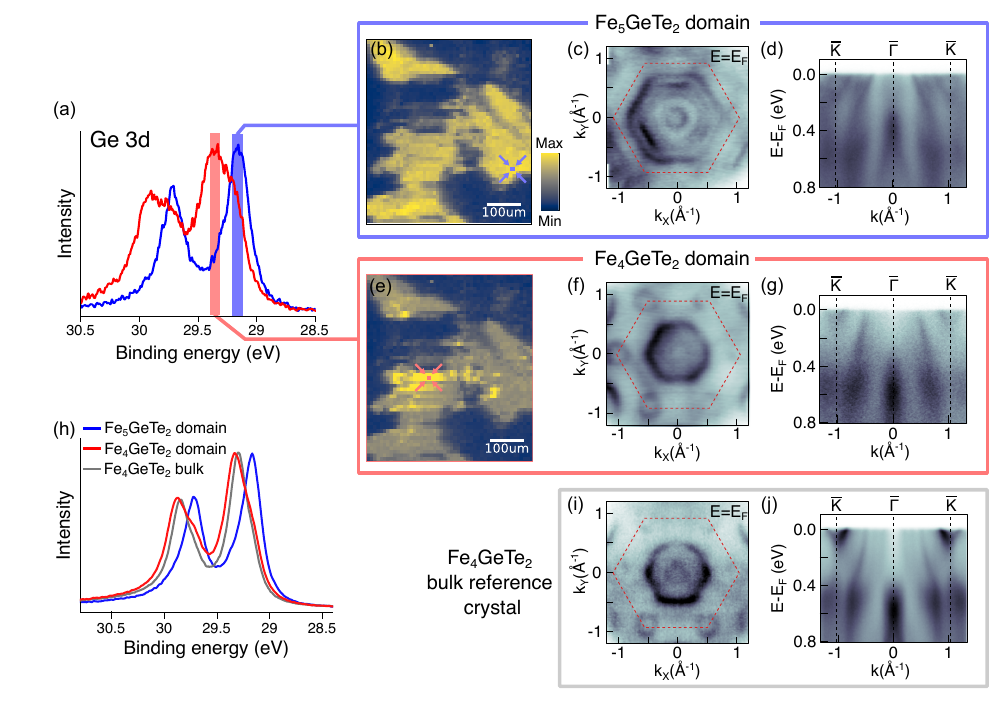}
	\caption{
		\footnotesize{Spatially resolved XPS and ARPES measurements. (a) Two different Ge 3d core level spectra, two examples of which are shown, are found dependening on the measurement position. Tracking the spatial variation of the Ge 3d core level within a 500$\mu$m $\times$ 600$\mu$m region of a cleaved Fe$_5$GeTe$_2$ crystal reveals shows a majority Fe$_5$GeTe$_2$ phase (blue trace, (b)) and a minority Fe$_4$GeTe$_2$ phase (red trace, (c)) (h$\nu$=160~eV, total energy resolution $\Delta$E = 25~meV). Higher statistics spectra on each termination and on a reference bulk Fe$_4$GeTe$_2$ crystal (h) support this assignment of the phases (h$\nu$=160~eV, $\Delta$E = 20~meV). Similarly, ARPES measurements of the Fe$_5$GeTe$_2$ phase (e,f) look markedly different from those of the Fe$_4$GeTe$_2$ phase (g,h), which in turn look essentially identical to measurements from a bulk Fe$_4$GeTe$_2$ crystal (i,j). Fermi surfaces (c,f,i) acquired with linear p-polarized h$\nu$=145~eV photons ($\Delta$E = 16~meV), cuts (d,g,j) acquired with linear s-polarized h$\nu$=108~eV photons ($\Delta$E = 25~meV). All measurements acquired at T=20K.  Note that image (i) was acquired with the sample rotated 90\textdegree{}, and this differing measurement geometry changes the intensity distribution of the pockets at the zone corners between features in (f) and (i).}
	}
 \label{fig:XPS}
\end{figure*}

The existence of two distinct Fe$_4$GeTe$_2$ and Fe$_5$GeTe$_2$ phases is also clearly resolvable in core-level photoemission spectroscopy, given sufficiently high energy- and spatial-resolution. Here we employ a photon beam with a footprint on the sample that is smaller than 10~$\mu$m $\times$ 15~$\mu$m. While this is much larger than the domain sizes suggested by Figure \ref{fig:STM}, in reality both the sizes of the two domain types, and the ratio of Fe$_5$GeTe$_2$ to Fe$_4$GeTe$_2$ in the mixed domain vary significantly across the sample and between cleaves. Hence by careful searching on the sample, relatively pure examples of each can be found. In Figure \ref{fig:XPS}a we show representative core level spectra for the two phases. Figures \ref{fig:XPS}b and e show the result of raster scanning the sample in front of the beam, building a spatially resolved map of the Ge 3d core level spectrum. Binding energy shifts in core level spectroscopy reflect differences in the local environment of the atom concerned, and these differences can be used as the basis of contrast in each map. Here it is based on the integrated intensity of the Ge 3d core level in the binding energy regions indicated in Figure \ref{fig:XPS}a, and shows clearly the existence of two different domains. For this specific scan the flakes were dominated by large areas of Fe$_5$GeTe$_2$ termination (Fig.\ref{fig:XPS}b), but the high spatial resolution afforded the observation of a second domain (Figure \ref{fig:XPS}e). Blue areas within these maps correspond to to very low overall intensity, i.e. regions with no sample or an improper cleave. Figure \ref{fig:XPS}h presents high resolution core level spectra, after searching the sample for the purest examples of each phase. The first important observation that confirms our assignment of these domains to Fe$_5$GeTe$_2$ and Fe$_4$GeTe$_2$ comes from comparison with a reference measurement taken from a bulk Fe$_4$GeTe$_2$ crystal (Figure \ref{fig:XPS}h, grey trace), which is almost identical to the spectrum from the putative Fe$_4$GeTe$_2$ domain.

With the same apparatus and the same photon beam footprint, angle-resolved photoemission spectroscopy (ARPES) measurements were also acquired. These are shown for the three cases just discussed: the Fe$_5$GeTe$_2$ termination (Fig. \ref{fig:XPS}c,d), the Fe$_4$GeTe$_2$ termination (Fig. \ref{fig:XPS}f,g) and the reference bulk Fe$_4$GeTe$_2$ crystal (Fig. \ref{fig:XPS}i,j). The two terminations of the Fe$_{5-x}$GeTe$_2$ crystal show very distinct Fermi surfaces, and we again see by the striking similarity with the reference sample (Figs. \ref{fig:XPS}f,g and Figs. \ref{fig:XPS}i,j) that the the minority termination in this case is indeed Fe$_4$GeTe$_2$. The final confirmation of this comes from temperature-dependent ARPES measurements.


\begin{figure*}
   \centering
	\includegraphics{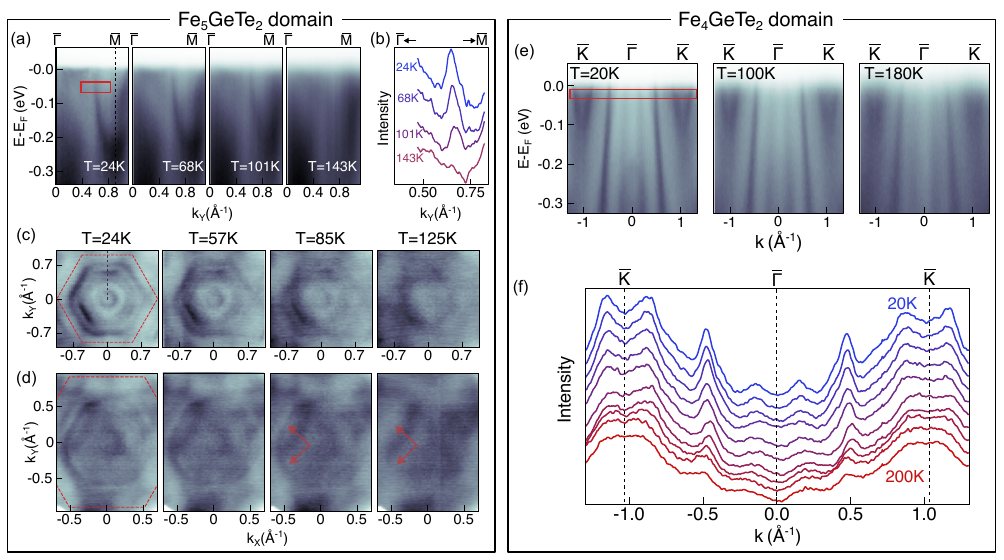}
	\caption{
		\footnotesize{Temperature dependent ARPES measurements for the Fe$_5$GeTe$_2$ regions (a-d) and Fe$_4$GeTe$_2$ (e,f). Unique to the Fe$_5$GeTe$_2$ termination is a sharp band along the $\bar{\Gamma}$-$\bar{M}$ direction that abruptly vanishes when heating through a magnetic transition at T$\approx$100~K. Two dimensional E-k cuts are shown in (a) (linear p-polarized h$\nu$=58~eV, $\Delta$E = 15~meV), along with momentum distribution curves extracted from the region of interest highlighted in red (b). After cooling the sample back to T=24~K, a second temperature sweep reproduced the observed band disappearance, highlighted by red arrows in (d). Constant energy surfaces are shown in (c) (linear p-polarized h$\nu$=145~eV, $\Delta$E = 15~meV) and (d) (linear p-polarized h$\nu$=58~eV, $\Delta$E = 15~meV). In contrast, similar measurements on the Fe$_4$GeTe$_2$ termination (e,f) along the $\bar{\Gamma}$-$\bar{K}$ direction (linear s-polarized h$\nu$=93~eV, $\Delta$E = 15~meV) show a continuous evolution, with all features remaining visible from 20~K to 200~K. 
  }
	}
 \label{fig:ARPES}
\end{figure*}

The sharp spectral features shown in Figure \ref{fig:XPS}c,d were obtained at a sample temperature of 20~K. Uniquely for the Fe$_5$GeTe$_2$ domains, some of these features abruptly vanish between 100~K and 125~K when warming the sample (Figure \ref{fig:ARPES}). Measurements (a,b) and (c,d) in Figure \ref{fig:ARPES} correspond to two consecutive temperature ramps, confirming that the transition is reproducible. The temperature of the transition matches that of a well-known magnetic ordering transition in Fe$_5$GeTe$_2$. While most of the iron atoms in the Fe$_5$GeTe$_2$ unit cell order ferromagnetically at the Curie temperature of 310~K, the fifth Fe atom in each unit cell continues to fluctuate until the crystal is cooled below T=120K. The primary evidence for this being a magnetic ordering transition comes from the appearance of a new Bragg reflection in neutron diffraction, with accompanying M\"{o}ssbauer spectroscopy showing a large magnetic hyperfine field emerging at the same temperature \cite{May2019b}. The transition also manifests in measurements of temperature dependent resistivity \cite{Ohta2021,May2019a,Tian2020}, magnetization \cite{May2019a,Tian2020,Zhang2020,Wu2021}, Seebeck coefficient \cite{May2019a} and electron diffraction\cite{Gao2020}, and notably is not observed when a small amount of the fifth Fe atoms in Fe$_5$GeTe$_2$ are substituted with Co \cite{Tian2020,May2020}. While a magnetic transition does occur in Fe$_4$GeTe$_2$ at a similar temperature \cite{Seo2020}, this is associated with a simple reorientation of the fully magnetically-ordered Fe atoms, as opposed to the order-disorder transition in Fe$_5$GeTe$_2$.

The simplest explanation linking this magnetic transition to the changes we observe in our ARPES measurements is the onset of exchange splitting when cooling through the transition, bringing a previously unoccupied band below the Fermi level. For 2D Stoner-like itinerant magnetism the exchange splitting would develop quite abruptly within approximately 10~K of the critical temperature, increasing only gently as the temperature is reduced further. An alternative possibility is that the low-temperature phase of Fe$_5$GeTe$_2$ resembles a strongly correlated Fermi-liquid system, with well-defined coherent quasiparticle peaks. At the onset of magnetic fluctuations when raising the temperature through the ordering transition, the phase coherence of itinerant electrons would become severely disrupted, and with it the quasiparticle residue. In this context it is interesting to note that resistivity curves appear to transition from a quadratic to linear temperature dependence through this transition \cite{May2019a}, which is a characteristic signature of a transition into Fermi liquid behaviour. In order to conclusively determine which mechanism is driving the observed bandstructure changes, a dedicated study employing much finer temperature steps near the transition would be required.

In contrast, temperature-dependent measurements from the Fe$_4$GeTe$_2$ phase show no such transition, and in fact besides overall broadening remain qualitatively unchanged up to the highest measured temperature of 200~K (Figure \ref{fig:ARPES}e, \ref{fig:ARPES}f). This is qualitatively similar to ARPES measurements of Fe$_3$GeTe$_2$ \cite{Xu2020}; the common factor in both cases is the absence of the 5th Fe atom and the richer magnetic ordering behaviour it brings. 

Our observations demonstrate that Fe deficiency in Fe$_{5-x}$GeTe$_2$ can generate spatially segregated domains with distinct atomic structures, Fermi-surface topologies, and temperature-dependent electronic responses. While a substantial collection of Fe$_{5-x}$GeTe$_2$ measurements can now be found in the literature, the possibility of phase segregation has not always been taken into account. Since basic magnetic properties such as the easy axis and ordering temperature differ markedly between Fe$_{5}$GeTe$_2$ and Fe$_{4}$GeTe$_2$, it is essential to be cautious when the region of interest is not fully characterized, the measurement position is not perfectly reproducible or insufficient spatial resolution results in convolution of the two domains. As is generally the case for multi-domain samples, the risk is that differences attributed to changes in some external parameter are, in reality, simply due to a change in the type of domain being sampled.

By correlating atomic-resolution STM with spatially resolved core-level spectroscopy and micro-ARPES, we provide a framework for identifying these phases in Fe$_5$GeTe$_2$ and isolating their respective electronic structures. New alloys of Fe$_{5-x}$GeTe$_2$  and Fe$_{3-x}$GaTe$_2$ with cobalt and nickel, of interest in order to tune the Curie temperature and magnetic anisotropy, bring inherently complex crystal structures and are highly prone to such phase separation \cite{Zhao2025,Ngaloy2024,Chen2022,Wang2024,Cho2025}. At the same time, these disorders also break the crystal symmetry and help to achieve self spin-orbit torque and topological spin textures.  These findings establish local stoichiometry as a key material parameter in van der Waals magnets and emphasize that spatially resolved composition and spectroscopic characterization is essential for interpreting its magnetic transitions, reconciling disparate experimental results, and developing reproducible van der Waals spintronic devices.

\section*{Acknowledgement}
The authors acknowledge financial support from European Innovation Council Graphene Flagship project 2DSPIN-TECH (No. 101135853), 2D TECH VINNOVA competence center (No. 2019-00068), FLAG-ERA Projects 2DSOTECH (VR No. 2021-05925) and MagicTune (No. 2023-06210), Swedish Research Council (VR) grants (Nos. 2025-03702 and 2021-04821), Areas of Advance (AoA) Materials at Chalmers, KAW-WISE (Wallenberg Initiative Materials Science for Sustainability), Spanish MCIN/AEI/10.13039/501100011033 through grant PID2023-149158OB-C44, as well as the Basque Government through grant IT2133-26. We acknowledge MAX IV Laboratory for time on the Bloch beamline. Research conducted at MAX IV, a Swedish national user facility, is supported by the Swedish Research council under contract 2018-07152, the Swedish Governmental Agency for Innovation Systems under contract 2018-04969, and Formas under contract 2019-02496.

\bibliography{ref_cleaned}

\end{document}